\documentclass[10pt,leqno]{amsart}

\usepackage[english]{babel}
\usepackage[utf8]{inputenc}
\usepackage[T1]{fontenc}
\usepackage{graphicx}
\usepackage{indentfirst}
\usepackage{csquotes}
\usepackage{amssymb,amsthm,amsmath,amsfonts}
\usepackage{mathrsfs}
\usepackage{xcolor}
\usepackage{paralist}
\usepackage{fancyhdr}
\usepackage{etoolbox}
\usepackage{booktabs}
\usepackage{multirow}
\usepackage{array}
\usepackage{tabularx}
\usepackage{makecell}
\usepackage{caption}
\usepackage{subcaption}
\usepackage{float}
\usepackage{textcomp}
\usepackage{algorithm}
\usepackage{algorithmicx}
\usepackage{algpseudocode}
\usepackage{listings}
\usepackage{url}
\usepackage{verbatim}
\usepackage[title]{appendix}

\usepackage[
backend=biber,
style=apa,
natbib=true,
sorting=nyt,
sortcites=true,
uniquename=false,
uniquelist=false
]{biblatex}
\usepackage{microtype}

\usepackage{hyperref}

\hypersetup{
    colorlinks=true,
    breaklinks=true,
    linkcolor=blue,
    citecolor=blue,
    filecolor=blue,
    urlcolor=blue,
    bookmarksopen=false,
    pdftitle={Tracing Temporal Profiles of Self-Regulated Learning in AI-Scaffolded Multi-Source Writing},
    pdfauthor={Onur Ramazan, Tongguang Li, Conrad Borchers, Mladen Raković, Rui Guan, Xinyu Li, Debarshi Nath, Yizhou Fan, Luzhen Tang, Rafael Ferreira Leite de Mello, Heba Abuzayyad-Nuseibah, and Dragan Gašević}
}

\DeclareFieldFormat{citehyperref}{%
  \DeclareFieldAlias{bibhyperref}{noformat}%
  \bibhyperref{#1}%
}

\DeclareFieldFormat{textcitehyperref}{%
  \DeclareFieldAlias{bibhyperref}{noformat}%
  \bibhyperref{%
    #1%
    \ifbool{cbx:parens}
      {\bibcloseparen\global\boolfalse{cbx:parens}}
      {}%
  }%
}

\savebibmacro{cite}
\savebibmacro{textcite}

\renewbibmacro*{cite}{%
  \printtext[citehyperref]{%
    \restorebibmacro{cite}%
    \usebibmacro{cite}%
  }%
}

\renewbibmacro*{textcite}{%
  \ifboolexpr{
    (
      not test {\iffieldundef{prenote}}
      and
      test {\ifnumequal{\value{citecount}}{1}}
    )
    or
    (
      not test {\iffieldundef{postnote}}
      and
      test {\ifnumequal{\value{citecount}}{\value{citetotal}}}
    )
  }
    {\DeclareFieldAlias{textcitehyperref}{noformat}}
    {}%
  \printtext[textcitehyperref]{%
    \restorebibmacro{textcite}%
    \usebibmacro{textcite}%
  }%
}

\AtBeginDocument{\setlength{\baselineskip}{16pt}}
\begin{document}

\title[Temporal Profiles of Self-Regulated Learning]
{Tracing Temporal Profiles of Self-Regulated Learning in AI-Scaffolded Multi-Source Writing}

\author[] {Onur Ramazan\textsuperscript{1,*}, Tongguang Li\textsuperscript{2}, Conrad Borchers\textsuperscript{3}, Mladen Rakovi\'c\textsuperscript{2}, Rui Guan\textsuperscript{2}, Xinyu Li\textsuperscript{2}, Debarshi Nath\textsuperscript{2}, Yizhou Fan\textsuperscript{4}, Luzhen Tang\textsuperscript{1}, Rafael Ferreira Leite de Mello\textsuperscript{5}, Heba Abuzayyad-Nuseibah\textsuperscript{6}, and Dragan Ga\v{s}evi\'c\textsuperscript{1,*}}

\thanks{\textsuperscript{1}The University of Hong Kong}
\thanks{\textsuperscript{2}Monash University}
\thanks{\textsuperscript{3}Vanderbilt University}
\thanks{\textsuperscript{4}Peking University}
\thanks{\textsuperscript{5}Federal Rural University of Pernambuco}
\thanks{\textsuperscript{6}Sharjah Education Academy}
\thanks{Onur Ramazan: \href{mailto:oramazan@hku.hk}{oramazan@hku.hk}; \href{https://orcid.org/0000-0002-0805-7103}{https://orcid.org/0000-0002-0805-7103}.}
\thanks{Tongguang Li: \href{mailto:tongguang.li@monash.edu}{tongguang.li@monash.edu}; \href{https://orcid.org/0000-0003-4616-5268}{https://orcid.org/0000-0003-4616-5268}.}
\thanks{Conrad Borchers: \href{mailto:c.borchers@vanderbilt.edu}{c.borchers@vanderbilt.edu}; \href{https://orcid.org/0000-0003-3437-8979}{https://orcid.org/0000-0003-3437-8979}.}
\thanks{Mladen Rakovi\'c: \href{mailto:mladen.rakovic@monash.edu}{mladen.rakovic@monash.edu}; \href{https://orcid.org/0000-0002-1413-1103}{https://orcid.org/0000-0002-1413-1103}.}
\thanks{Rui Guan: \href{mailto:rui.guan@monash.edu}{rui.guan@monash.edu}; \href{https://orcid.org/0009-0006-4789-3741}{https://orcid.org/0009-0006-4789-3741}.}
\thanks{Xinyu Li: \href{mailto:xinyu.li1@monash.edu}{xinyu.li1@monash.edu}; \href{https://orcid.org/0000-0003-2681-4451}{https://orcid.org/0000-0003-2681-4451}.}
\thanks{Debarshi Nath: \href{mailto:debarshi.nath@monash.edu}{debarshi.nath@monash.edu}; \href{https://orcid.org/0000-0003-0796-7444}{https://orcid.org/0000-0003-0796-7444}.}
\thanks{Yizhou Fan: \href{mailto:fyz@pku.edu.cn}{fyz@pku.edu.cn}; \href{https://orcid.org/0000-0003-2777-1705}{https://orcid.org/0000-0003-2777-1705}.}
\thanks{Luzhen Tang: \href{mailto:luzhen_tang@connect.hku.hk}{luzhen\_tang@connect.hku.hk}; \href{https://orcid.org/0009-0005-0102-5677}{https://orcid.org/0009-0005-0102-5677}.}
\thanks{Rafael Ferreira Leite de Mello: \href{mailto:rafael.mello@ufrpe.br}{rafael.mello@ufrpe.br}; \href{https://orcid.org/0000-0003-3548-9670}{https://orcid.org/0000-0003-3548-9670}.}
\thanks{Heba Abuzayyad-Nuseibah: \href{mailto:hanuseibah@sea.ac.ae}{hanuseibah@sea.ac.ae}; \href{https://orcid.org/0000-0002-5691-2645}{https://orcid.org/0000-0002-5691-2645}.}
\thanks{Dragan Ga\v{s}evi\'c: \href{mailto:dgasevic@hku.hk}{dgasevic@hku.hk}; \href{https://orcid.org/0000-0001-9265-1908}{https://orcid.org/0000-0001-9265-1908}.}
\thanks{\textsuperscript{*}Corresponding authors: Onur Ramazan and Dragan Ga\v{s}evi\'c.}

\date{}


\begin{abstract}
Self-regulated learning (SRL) unfolds through regulatory processes that change over the course of a task and is a strong predictor of learning outcomes. Temporal learning analytics has increasingly modeled these dynamics, showing how regulatory processes unfold and combine over time. However, it remains unclear what preserving the temporal organization of regulatory processes adds to what can be learned from learners’ overall levels of engagement, and whether identified temporal patterns reflect regulation rather than task-production activity. We examined the added value of temporal representation using trace data from 601 secondary students across five countries completing an AI-scaffolded multi-source writing task. Event logs were mapped to processes grounded in the COPES model of SRL and represented across successive 3-minute periods. Dynamic Time Warping and clustering identified two temporal patterns characterized primarily by searching and time monitoring. Temporal and aggregate representations produced substantially different patterns of learner grouping, while differences in writing-related task production across the patterns were small. The two temporal patterns were sensitive to sampling and temporal granularity and should therefore be interpreted as context-dependent configurations of regulatory activity. The findings show that preserving when regulatory processes occur provides information about the organization of SRL beyond learners’ overall levels of regulatory engagement.

\end{abstract}

\maketitle

\section*{Notes for Practice}
\begin{itemize}
\item Teachers and learning systems should not interpret writing quantity alone as evidence of self-regulation; regulatory activity such as searching, time monitoring and standards use should be monitored separately.
\item Adaptive scaffolds may be more useful when they consider learners' recent regulatory trajectories instead of isolated actions such as a single rubric view or timer check.
\item Temporal profiles should be used as diagnostic signals for support, not as fixed classifications of durable learner attributes.
\end{itemize}

\section{Introduction and Related Work}

Self-regulated learning (SRL) is a set of learning processes in which learners plan, monitor, control and adapt their cognition, motivation, behavior and use of resources during learning \parencite{WinneHadwin1998,Zimmerman2000}. Over several decades, researchers have documented that students who regulate their learning effectively tend to achieve stronger academic outcomes across educational levels and learning environments \parencite{Dent2016}. In digital learning environments, SRL is considered particularly critical because learners are often expected to independently navigate and manage multiple sources of information available for a learning task, monitor progress relative to task requirements and assessment standards, and make strategic decisions with limited direct teacher guidance \parencite{Bannert2014,Winne2022}. The demands for independent navigation, monitoring and strategic decision-making are amplified in multi-source writing tasks where learners must comprehend and evaluate source texts, select relevant information, integrate it into an evolving essay draft, and produce a coherent written response while managing time and task requirements \parencite{Britt2018,Graham2017,List2019,Rakovic2022}.

The increasing integration of artificial intelligence (AI) into writing and learning environments intensifies the need to understand SRL as a dynamic process rather than as a static learner attribute. AI tools can provide adaptive prompts, feedback and scaffolds that support students' regulatory activity, but they can also shift or obscure the locus of regulation when learners rely on automated support without engaging in the underlying cognitive and metacognitive work themselves \parencite{Darvishi2024,Fan2025,Yan2024}. Therefore, recent work on generative AI (GenAI) in education has emphasized the importance of promoting learner agency, distinguishing performance gains from durable learning and designing AI systems that augment rather than replace human regulation \parencite{Li2025b,Yan2025}. Learning analytics (LA) uses data from digital learning environments to understand and support learning processes. For LA to contribute meaningfully to AI-supported writing, it needs to provide valid, interpretable and practical evidence about how students regulate their learning over time.

\subsection{Trace-Based Measurement of Self-Regulated Learning}
Trace data are a promising source of evidence about how SRL unfolds over time. As learners interact with digital environments, they generate fine-grained, timestamped records of actions such as page navigation, mouse clicks, annotation creation, timer checks, planner use and writing events \parencite{Roll2015,Winne2020}. Compared with retrospective self-reports, trace data can capture learning processes as they unfold naturally without relying on learners' memory or interrupting task engagement \parencite{Veenman2011,WinnePerry2000}. Learning analytics researchers have increasingly used trace data to measure SRL in online learning, intelligent tutoring systems, writing environments and multimodal learning settings \parencite{Fan2022,Molenaar2023,Osakwe2024,Saint2020b}. However, the validity of trace-based SRL measurement depends on how raw event logs are transformed into theoretically meaningful learning processes \parencite{Winne2020}. The same observable action may support different inferences depending on the task context, interface affordances, timing and theoretical framework used to interpret the action. Trace data are therefore not self-explanatory because they require principled operationalization, validation and interpretation.

Theoretical models of SRL provide a basis for interpreting trace data as regulatory processes. The COPES model conceptualizes SRL as recursive interactions among Conditions, Operations, Products, Evaluations and Standards \parencite{WinneHadwin1998,Winne2018a}. In the COPES framework, learners work within task and contextual conditions, apply cognitive and metacognitive operations, produce learning products, evaluate those products against standards and adapt their activity over time. The COPES model is particularly relevant for trace-based learning analytics because these operations such as searching, monitoring, assembling, rehearsing and translating can be linked to observable learner actions in digital environments \parencite{Winne2018b,Winne2022}. In the present study, the process library refers to the documented set of operational rules used to translate low-level event data into COPES-grounded SRL process categories. In the present trace mapping, learner actions such as page navigation, annotation use, timer checks, rubric or instruction views and essay-editor actions were mapped to theoretically defined processes such as Searching, Monitoring for Time Constraints, Standards and Writing-related Operations. Prior work has shown that COPES-grounded process libraries can be used to map event logs to SRL processes and that such mappings can be validated through comparison with established SRL frameworks and through associations with performance outcomes \parencite{Fan2022,Nath2025,Osakwe2024}. Recent work has also demonstrated that trace-derived COPES indicators can form interpretable dimensions of SRL in AI-scaffolded writing environments including standards use, time monitoring, searching, annotation monitoring, surveying resources and surveying task requirements \parencite{BlindedUnderReview}. In the present study, regulation is operationalized as observable engagement in COPES-grounded processes through which learners define the task, consult standards, search for relevant information, monitor time constraints, monitor annotations and survey available resources. The operational definition of regulation focuses on trace-observable regulatory engagement rather than on unobserved internal evaluations or causal claims that a learner changed strategy because a prior strategy was judged ineffective. Sustained engagement in the same process and shifts between processes can therefore both be treated as part of regulatory engagement when they reflect task-relevant use of the learning environment, but the present analyses do not infer the learner's internal reason for sustaining or changing a strategy.

A major limitation of much trace-based SRL research is that temporally rich data are often compressed into aggregate indicators such as the total number of rubric views, total time spent writing, number of annotations or frequency of page transitions. Aggregate indicators are useful but incomplete. SRL is not simply a matter of how much learners engage in certain actions as it is also a matter of when those actions occur, how they are sequenced and how learners coordinate different regulatory processes in response to evolving task demands \parencite{Bannert2014,Nath2025}. A learner who checks the rubric early, monitors annotations during drafting and returns to the timer near the end of the task may be regulating differently from a learner who performs the same actions in a compressed or reactive manner near the deadline. Aggregate counts and durations can mask distinctions in timing, sequencing and coordination, which limits the ability of learning analytics systems to deliver timely and process-sensitive support.

\subsection{Temporal Analysis of Self-Regulated Learning}
Recent methodological work has addressed the loss of temporal information in aggregate SRL indicators through process mining, sequence analysis, ordered network analysis, temporal clustering and multimodal analytics \parencite{Bannert2014,Saint2020a,Saint2022,Nath2024,Zhao2025}. Closely related studies have used temporal and sequential methods to examine SRL strategies, time management and learning processes in trace data, including time-series approaches to temporal SRL patterns in multi-source writing and temporal analyses of adaptation or AI-use trajectories in AI-supported writing contexts \parencite{AhmadUzir2020,Saint2020a,Alghamdi2025,Alghamdi2026,Yang2026}. Temporal and sequential SRL studies establish that temporal modeling can reveal aspects of SRL that are obscured when learners' activity is summarized across the whole task as aggregate counts or durations.

A question that remains less well understood is what preserving the temporal organization of regulatory processes adds beyond aggregate representations of those same processes. Put differently, prior work has shown that SRL can be modeled over time using sequential and time-sensitive representations \parencite{AhmadUzir2020,Saint2020a,Alghamdi2025}, but has rarely tested whether knowing when particular regulatory processes occur changes what we learn about learners’ regulation compared with knowing only how much they engage in those processes overall. The distinction between knowing when regulatory processes occur and knowing how much learners engage in those processes is particularly relevant to trace-based SRL measurement, where indicators are commonly derived from the frequency or duration of theoretically interpreted processes \parencite{Fan2022,Osakwe2024,Winne2020}. It therefore remains unclear whether temporal representations identify patterns of regulation that would be obscured by such aggregate indicators and whether these patterns are primarily driven by regulatory organization or by differences in the amount of writing activity recorded during the task. The distinction between writing as a cognitive or regulatory operation and writing as task production is analytic rather than conceptual because writing can instantiate cognitive and regulatory operations in a multi-source writing task, but simple writing duration or frequency may also reflect task production, typing behavior or output demands. The present study addresses these questions by representing previously established COPES-based regulatory dimensions as temporal trajectories across the task, directly comparing the resulting patterns with aggregate representations of the same processes and retaining writing-related activity as a descriptor to examine whether the identified temporal patterns were reducible to writing quantity.

\subsection{The Present Study}

Prior research has shown that learners can exhibit different temporal patterns of SRL during learning tasks, including multi-source writing \parencite{Alghamdi2025}. However, less is known about the temporal patterns formed by the COPES-based regulatory dimensions identified in recent trace-based measurement work \parencite{Osakwe2024,BlindedUnderReview}. The present study therefore first examined how these regulatory processes unfolded across task time.

\textbf{RQ1.} \textit{What temporal patterns characterized learners’ regulatory engagement?}

Identifying temporal patterns alone provides limited insight into how regulation is organized within them. Prior work has shown that the sequencing and transitions among SRL processes can provide information about how learners coordinate their regulation over time \parencite{Saint2020a,AhmadUzir2020}. We therefore examined how the regulatory processes were organized within the temporal patterns identified in RQ1.

\textbf{RQ2.} \textit{How were regulatory processes organized within the identified temporal patterns?}

Prior temporal research has demonstrated that SRL can be modeled over time \parencite[e.g.,][]{Alghamdi2025}, but has rarely tested what preserving this temporal organization adds beyond aggregate representations of the same processes. The distinction between temporal organization and aggregate engagement is important because trace-based SRL indicators are commonly summarized through frequencies or durations \parencite{Fan2022,Osakwe2024}. The present study therefore compared the temporal patterns with aggregate representations of the same regulatory processes.

\textbf{RQ3.} \textit{What did temporal representations reveal beyond aggregate representations of the same regulatory processes?}

Trace data from writing tasks also capture substantial task-production activity alongside regulatory activity. Writing frequency and duration can reflect production behavior as well as cognitive and regulatory processes, making it important to establish whether identified temporal patterns primarily reflect regulation rather than differences in how much students write \parencite{Winne2020,Fan2022}. The present study therefore examined writing-related activity separately from the regulatory processes used to identify the temporal patterns.

\textbf{RQ4.} \textit{How did writing-related task production differ across the identified temporal patterns?}

We examined the four research questions with secondary students engaged in AI-scaffolded multi-source writing across multiple national contexts. The findings showed that preserving the temporal organization of regulatory processes revealed distinctions that were not recovered from aggregate measures alone, while differences in writing-related task production across the identified patterns were small. The study findings show the value of considering when regulatory processes occur, alongside how much learners engage in them overall.

\section{Methods}

The present study analyzed temporal SRL patterns in a 45-minute AI-scaffolded multi-source writing task. The task required students to coordinate multiple regulatory processes, including reviewing task requirements, consulting standards, searching across source materials, monitoring annotations and monitoring time while also producing an essay. The methods below describe the data source, COPES-grounded trace mapping, temporal representation, clustering and robustness analyses. Writing-related operations were excluded from the primary clustering model and retained as task-production descriptors.

\subsection{Data}

The data (Table \ref{tab:copes_mapping}) consisted of timestamped event logs generated in a Moodle-based learning environment embedded with analytics-based GenAI scaffolds. Students completed a 45-minute multi-source writing task in which they read source materials about Artificial Intelligence and the Future of Medicine and wrote an essay explaining how AI may affect medicine in the near future. The environment included source navigation, task instructions, a scoring rubric, annotation tools, a planner, a timer, an annotation search panel and an essay editor. Because the scaffolds were triggered based on learners' ongoing activity, the temporal trajectories analyzed in the present study should be interpreted as patterns emerging within an adaptive learner-system environment rather than as purely learner-generated regulation.

Each trace record contained learner and event metadata, including timing, process labels, action labels, target objects and source information. The field process\_label2 was used to map events to COPES-grounded SRL processes. The focal categories were Standards, Searching, Surveying Task Requirement, Monitoring for Time Constraints, Monitoring for Text Annotations, Surveying Available Resources and Writing-related Operations. Events labeled as NOT\_RECOGNIZED, blank or system-level actions not attributable to learner-initiated behavior were excluded. Although essay scores and pre-task knowledge scores were available, the present analysis focused on the identification, interpretation, stability and recoverability of temporal SRL patterns rather than outcome prediction.

\begin{table*}[htbp]
\caption{COPES-grounded process categories mapped from trace data}
\label{tab:copes_mapping}
\centering
\small
\setlength{\tabcolsep}{4pt}
\renewcommand{\arraystretch}{1.15}
\begin{tabularx}{\textwidth}{@{}p{0.22\textwidth}p{0.13\textwidth}X@{}}
\toprule
\makecell[l]{Analytic SRL\\category} & 
\makecell[l]{Process\\codes} & 
Operational interpretation \\
\midrule
Standards & SASBTS & Consulting or applying task instructions, scoring criteria or planning standards during task engagement \\
Searching & OS1, OS3 & Searching annotations or navigating source materials to locate relevant information \\
Surveying Task Requirement & CSTR & Reviewing task overview, instructions, goals or scoring criteria during task definition \\
Monitoring for Time Constraints & CMTC & Opening or checking the timer to monitor remaining task time \\
Monitoring for Text Annotations & OM2, OM3 & Creating, reviewing, selecting, editing or deleting highlights and annotations to monitor source relevance \\
Surveying Available Resources & CSAR & Using the table of contents or navigation structure to inspect available task resources \\
Writing-related Operations & O.A, O.R, O.T & Composing, reproducing, assembling or transforming source information into essay text \\
\bottomrule
\end{tabularx}

\vspace{1mm}
\begin{minipage}{\textwidth}
\end{minipage}
\end{table*}

\subsection{Participants}

Participants were 601 secondary school students in Grades~7--10 from Australia, Brazil, China, India, and the United Arab Emirates (UAE). The study was completed in classroom settings. Participants had a mean age of 13.34 years (\textit{SD} = 1.01). The sample comprised 273 male students, 302 female students, and 26 students who reported another gender or did not specify their gender. Country-level sample sizes were as follows: Australia (\textit{n} = 85), Brazil (\textit{n} = 76), China (\textit{n} = 211), India (\textit{n} = 92) and the UAE (\textit{n} = 137).

Task language varied by country and school context. Students in China completed the task in Simplified Chinese, students in Brazil completed it in Portuguese. Students in Australia, India and the UAE completed it in English. In India and the UAE, English was the official school language, and thus was also used for the task. Before the writing task, students completed a short training module introducing the learning environment and its tools. Ethics approval, school permission, parental consent and student assent were obtained according to local requirements at each participating site [Project ID: Anonymised].

\subsection{Data Operations and Preprocessing}

Raw logs were ordered by user\_id and process\_starttime to reconstruct each learner's event sequence. Events were retained only if they had valid learner identifiers, valid timing information and process labels corresponding to the focal COPES-grounded SRL categories. Event timestamps were normalized relative to each learner's session\_start and clipped to the 45-minute task interval.

The retained events were aggregated into seven SRL categories: Standards, Searching, Surveying Task Requirement, Monitoring for Time Constraints, Monitoring for Text Annotations, Surveying Available Resources and Writing-related Operations. Lower-level codes were collapsed when they represented the same theoretical process, and the resulting categories were used as temporal process categories rather than aggregate scale scores. The mapped processes represent theoretically grounded interpretations of observable learner actions rather than direct evidence of internal cognitive or metacognitive states. 

Prior work in temporal learning analytics has emphasized that the choice of time window and granularity level is a consequential analytical decision that must be aligned with the temporal construct under study \parencite{Tempelaar2023}. Accordingly, each 45-minute session was segmented into 15 consecutive 3-minute windows. The 3-minute window length was selected to balance temporal resolution with sparsity: shorter windows can preserve more fine-grained timing but increase sparse or inactive windows whereas longer windows can smooth over brief regulatory episodes, a trade-off consistent with documented challenges of time segmentation in trace-based SRL research \parencite{Du2023}. For each student, time window and SRL process, we computed the proportion of active time spent in that process: $x_{i,w,p} = \sum d_{i,w,p}/L_w$, where $d_{i,w,p}$ is the duration of process $p$ for learner $i$ within window $w$, and $L_w$ is the window length. The window-level process proportions produced a multivariate time series for each learner, representing how their SRL engagement changed over the task. Sensitivity analyses using 2-minute and 5-minute windows examined whether the broad pattern structure depended on this temporal granularity.

For sequence analyses, each time window was assigned a dominant SRL process, defined as the process with the highest proportional active time in that window. Windows with no focal regulatory activity were coded as inactive. This symbolic representation was used only for motif and transition interpretation, not for clustering. Because it reduces each window to a single categorical state, motif and transition results are interpreted as summaries of dominant regulatory organization rather than complete representations of all activity.

Writing-related operations were excluded from the primary clustering model for RQ1--RQ3 to identify temporal patterns of regulatory engagement without allowing profiles to be driven primarily by text production. This separation is analytic rather than a claim that writing is unrelated to regulation. Consistent with prior trace-based scale validation work in which writing indicators did not form a stable regulatory factor \parencite{BlindedUnderReview}, writing-related operations were retained as descriptors for RQ4.

\subsection{Data Analyses}
All analyses were conducted in R using RStudio. The analytic workflow combined pattern detection, interpretive refinement and robustness assessment with additional robustness and implementation-context checks reported after the main profile analyses. Preliminary descriptive analyses examined the frequency, duration and temporal distribution of each SRL process to evaluate data quality and assess whether observed patterns were consistent with plausible task engagement.

For RQ1, temporal SRL patterns were identified using Dynamic Time Warping combined with partitioning around medoids (DTW-PAM). DTW computed pairwise distances between learners' multivariate regulatory trajectories and PAM clustered learners based on the resulting distance matrix. The multivariate DTW implementation used Euclidean local costs without an explicit warping-window constraint. Before distance computation, temporal features were winsorized at the 1st and 99th percentiles and standardized across learners. Windows without recorded regulatory activity were represented by zero-valued process features. Because DTW allows local temporal alignment, the identified patterns represent similarities in regulatory progression rather than strict correspondence in the absolute timing of individual actions. Candidate solutions from $k = 2$ to $k = 6$ were compared using mean silhouette width \parencite{Rousseeuw1987}, cluster size, bootstrap stability and theoretical interpretability. Solutions with clusters smaller than 3\% of the sample or fewer than 10 students were considered unstable, and the primary solution was selected from acceptable solutions based on the highest mean silhouette value. Profile labels were assigned through researcher interpretation of temporal centroids and process distributions in relation to the COPES framework and task context.

For RQ2, the temporal organization of regulatory processes within each profile was examined using dominant-process sequences, motif analysis and transition analysis. Motif analysis identified recurrent two-step subsequences of dominant states, with support defined as the proportion of learners in a profile whose active sequence contained the motif at least once \parencite{Kinnebrew2013,Nath2024}. Transition analysis estimated probabilities of moving from one dominant state to another across adjacent windows \parencite{Bannert2014,Saint2020a}. To examine whether frequent transitions reflected organization beyond process prevalence, we also computed transition lift relative to destination-process base rates within each profile. Because both analyses reduced each window to a single categorical state, the results are interpreted as summaries of dominant regulatory organization rather than complete representations of all activity.

For RQ3, the aggregate-only baseline used total regulatory durations and event counts. We compared an aggregate-only PAM solution with the DTW-PAM temporal profiles using adjusted Rand indices and raw agreement after one-to-one label alignment, and compared aggregate-feature classification with classification from segmented temporal regulatory features.

For RQ4, writing-related task-production behavior was examined after clustering. Writing-related operations were retained as descriptors, and between-profile differences in writing duration and writing event frequency were summarized using means, standard deviations, mean differences, Cohen's $d$ and bootstrap 95\% confidence intervals.

Additional robustness and sensitivity analyses examined cluster stability, label recoverability, temporal granularity and implementation context. Bootstrap cluster stability was examined using adjusted Rand indices \parencite{Efron1994,Hubert1985}. Recoverability was assessed using a multinomial logistic regression classifier trained to predict profile membership from the 3-minute regulatory temporal features in a stratified 70/30 train-test split. Because profile labels were derived from the full DTW-PAM solution before the split, this analysis was interpreted as a recoverability check rather than as independent profile reproduction \parencite{Rodriguez2018,Tibshirani2005}. Model performance was evaluated using accuracy, balanced accuracy, macro-F1 and profile-specific precision, recall and F1, with bootstrap 95\% confidence intervals over the test set.

Temporal granularity was examined by repeating the clustering procedure using 2-minute and 5-minute windows and comparing the resulting solutions with the primary 3-minute solution. To assess the consistency of temporal profile characteristics across window lengths, we compared profile-level regulatory trajectories using Pearson correlations and root mean square error (RMSE) after linear interpolation onto a common time grid. We additionally assessed cluster consistency through consensus clustering using 500 bootstrap resamples. Pairwise consensus was calculated as the proportion of resamples in which two learners were assigned to the same cluster among resamples containing both learners. Within-profile and between-profile consensus values were compared to evaluate the reproducibility of the identified grouping structure. Profile distributions by country and task language were examined using chi-square tests with simulated p-values and Cramer's $V$, and scaffold exposure was summarized using the total number of scaffold messages received and whether students received at least one scaffold. Uncertainty was summarized where possible using bootstrap ARI intervals, binomial confidence intervals for motif support and transition probabilities, and bootstrap confidence intervals for writing-related between-profile differences.

\begin{figure*}[htbp]
\centering
\includegraphics[width=\textwidth]{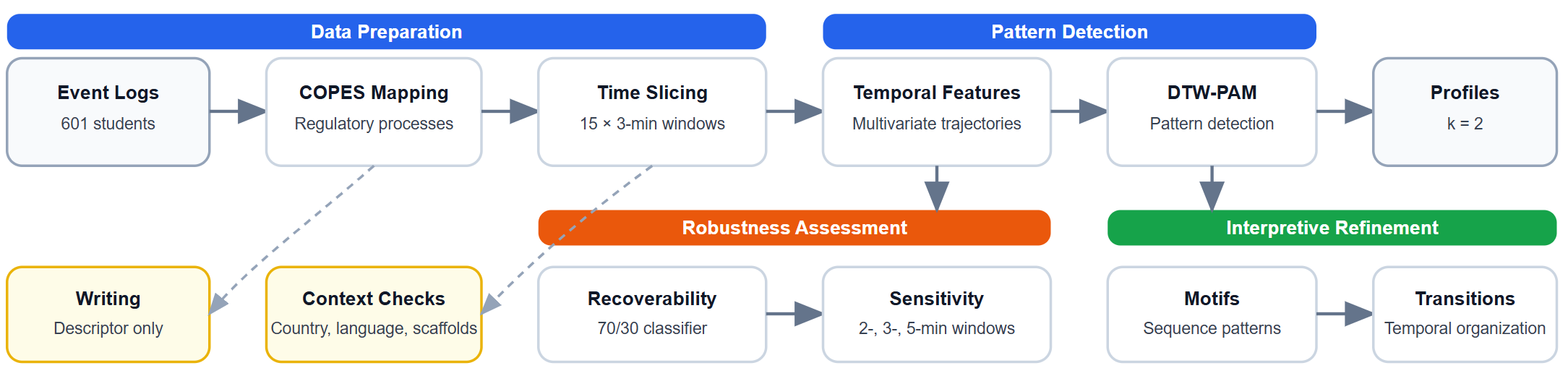}
\caption{Analytic workflow for identifying, interpreting and assessing the robustness of temporal SRL patterns.}
\label{fig:workflow}
\end{figure*}

\section{Results}

\subsection{Trace Mapping and Regulatory Process Coverage}

The raw dataset contained 53,808 timestamped event records from 601 students. After applying the COPES-grounded process mapping and excluding events not attributable to learner-initiated regulatory activity, 29,722 mapped SRL/process events were retained. All retained events had valid timestamps and plausible durations within the 45-minute task interval, resulting in a final analytic sample of 601 students with valid temporal trace data.

Searching was the most frequent regulatory process (9,146 events; total duration = 129,133,573 ms; 593 students), followed by Monitoring for Text Annotations (5,567 events; 23,895,687 ms; 379 students), Monitoring for Time Constraints (3,093 events; 29,502,625 ms; 519 students), Surveying Available Resources (2,420 events; 11,602,945 ms; 544 students), Surveying Task Requirement (1,622 events; 15,437,084 ms; 492 students), and Standards (724 events; 1,973,659 ms; 290 students). Writing-related operations were observed for all students with 7,150 events and 278,971,249 ms of total duration. The process coverage results indicate that the process library generated sufficient coverage for temporal profiling, while the prevalence of writing-related operations supported treating writing as a task-production descriptor rather than as a regulatory clustering feature.

\subsection{RQ1: Temporal Patterns of Regulatory Engagement}

The DTW-PAM analysis selected a two-profile solution as the primary clustering model. Candidate solutions from k = 2 to k = 6 are shown in Table \ref{tab:cluster_solutions}. All candidate solutions met the minimum cluster size criterion, and the two-profile solution had the highest mean silhouette value among acceptable solutions. The value was modest (0.149), indicating limited separation. The final solution classified 479 students into Profile 1 and 122 students into Profile 2. Because cluster separation was modest, the profiles are interpreted as temporal regulatory patterns that characterize task-level organization in this dataset rather than as fixed durable learner attributes.

\begin{table}[htbp]
\caption{Candidate DTW-PAM cluster solutions for regulatory-only temporal trajectories}
\label{tab:cluster_solutions}
\centering
\small
\setlength{\tabcolsep}{4pt}
\renewcommand{\arraystretch}{1.15}
\begin{tabularx}{\linewidth}{@{}c c c c X@{}}
\toprule
$k$ & 
\makecell{Mean\\silhouette} & 
\makecell{Minimum\\cluster size} & 
\makecell{Maximum\\cluster size} & 
Cluster sizes \\
\midrule
2 & 0.149 & 122 & 479 & 479; 122 \\
3 & 0.113 & 109 & 381 & 111; 381; 109 \\
4 & 0.134 & 49  & 371 & 371; 84; 97; 49 \\
5 & 0.119 & 45  & 310 & 310; 79; 91; 76; 45 \\
6 & 0.055 & 42  & 219 & 219; 63; 87; 73; 117; 42 \\
\bottomrule
\end{tabularx}

\vspace{1mm}
\begin{minipage}{\linewidth}
\footnotesize Note. All candidate solutions met the minimum cluster size criterion. The two-profile solution had the highest mean silhouette value among acceptable solutions.
\end{minipage}
\end{table}

Based on temporal centroids and process distributions, Profile 1 was labeled Search-Oriented Regulators whereas Profile 2 was labeled Time-Monitoring Regulators. Search-Oriented Regulators showed stronger emphasis on searching and information navigation across task time, whereas Time-Monitoring Regulators showed substantially greater engagement with monitoring time constraints. The labels were assigned through interpretive refinement of the computational patterns in relation to the COPES framework and the task context.

\subsection{RQ2: Temporal Organization of Regulatory Processes}

Table \ref{tab:motifs} summarizes the most frequent active two-step motifs by profile. For Search-Oriented Regulators, the most frequent active motif was Searching $\rightarrow$ Searching, observed for 396 of 479 learners, support = 0.827, 95\% CI [0.790, 0.860]. Other common motifs included Searching $\rightarrow$ Monitoring for Time Constraints, support = 0.392, 95\% CI [0.348, 0.438], Monitoring for Time Constraints $\rightarrow$ Searching, support = 0.290, 95\% CI [0.250, 0.333], Searching $\rightarrow$ Monitoring for Text Annotations, support = 0.219, 95\% CI [0.183, 0.259], and Monitoring for Text Annotations $\rightarrow$ Searching, support = 0.209, 95\% CI [0.173, 0.248].

For Time-Monitoring Regulators, the most frequent active motifs were Searching $\rightarrow$ Monitoring for Time Constraints, support = 0.754, 95\% CI [0.668, 0.828], Monitoring for Time Constraints $\rightarrow$ Monitoring for Time Constraints, support = 0.746, 95\% CI [0.659, 0.820], Searching $\rightarrow$ Searching, support = 0.689, 95\% CI [0.598, 0.769], and Monitoring for Time Constraints $\rightarrow$ Searching, support = 0.607, 95\% CI [0.514, 0.694]. The frequent time-monitoring motifs indicate that the Time-Monitoring profile was characterized by a greater salience of time monitoring as a dominant regulatory state.

\begin{table*}[htbp]
\caption{Top active two-step motifs by temporal profile}
\label{tab:motifs}
\centering
\scriptsize
\setlength{\tabcolsep}{4pt}
\renewcommand{\arraystretch}{1.15}
\begin{tabularx}{\textwidth}{@{}p{0.23\textwidth}X p{0.12\textwidth} p{0.08\textwidth} p{0.13\textwidth}@{}}
\toprule
Profile & Motif & \makecell[l]{Learner\\count} & Support & 95\% CI \\
\midrule
Search-Oriented Regulators & Searching $\rightarrow$ Searching & 396/479 & 0.827 & [0.790, 0.860] \\
Search-Oriented Regulators & Searching $\rightarrow$ Monitoring for Time Constraints & 188/479 & 0.392 & [0.348, 0.438] \\
Search-Oriented Regulators & Monitoring for Time Constraints $\rightarrow$ Searching & 139/479 & 0.290 & [0.250, 0.333] \\
Search-Oriented Regulators & Searching $\rightarrow$ Monitoring for Text Annotations & 105/479 & 0.219 & [0.183, 0.259] \\
Search-Oriented Regulators & Monitoring for Text Annotations $\rightarrow$ Searching & 100/479 & 0.209 & [0.173, 0.248] \\
Time-Monitoring Regulators & Searching $\rightarrow$ Monitoring for Time Constraints & 92/122 & 0.754 & [0.668, 0.828] \\
Time-Monitoring Regulators & Monitoring for Time Constraints $\rightarrow$ Monitoring for Time Constraints & 91/122 & 0.746 & [0.659, 0.820] \\
Time-Monitoring Regulators & Searching $\rightarrow$ Searching & 84/122 & 0.689 & [0.598, 0.769] \\
Time-Monitoring Regulators & Monitoring for Time Constraints $\rightarrow$ Searching & 74/122 & 0.607 & [0.514, 0.694] \\
Time-Monitoring Regulators & Searching $\rightarrow$ Monitoring for Text Annotations & 23/122 & 0.189 & [0.123, 0.269] \\
\bottomrule
\end{tabularx}

\vspace{1mm}
\begin{minipage}{\textwidth}
\footnotesize Note. Motif support refers to the proportion of learners in a profile whose active dominant-process sequence contained the motif at least once. Motifs containing inactive windows were excluded.
\end{minipage}
\end{table*}

Transition probabilities provided complementary evidence about within-profile temporal organization. In the Search-Oriented profile, Searching most often transitioned back to Searching, p = 0.534, 95\% CI [0.515, 0.554]. Searching transitioned to Monitoring for Time Constraints with lower probability, p = 0.100, 95\% CI [0.089, 0.112]. In the Time-Monitoring profile, Monitoring for Time Constraints repeated with p = 0.428, 95\% CI [0.384, 0.472], and Searching transitioned to Monitoring for Time Constraints with p = 0.311, 95\% CI [0.271, 0.353].

Because frequent motifs can partly reflect the base rates of individual processes, we also examined transition lift relative to destination-process base rates within each profile. The transition-lift analysis suggested that the most common motifs should be interpreted descriptively rather than as evidence of over-represented transitions beyond base rates. For example, Searching $\rightarrow$ Searching was common in the Search-Oriented profile, but its lift was below 1.0, indicating that its frequency was partly explained by the high prevalence of searching as a dominant state. Similarly, the Time-Monitoring profile was characterized by frequent Searching $\rightarrow$ Monitoring for Time Constraints and Monitoring for Time Constraints $\rightarrow$ Monitoring for Time Constraints motifs, but the frequent time-monitoring motifs also reflected the greater prevalence of time monitoring in this profile. Therefore, motif and transition results are best interpreted as describing profile-specific sequential organization of dominant states rather than as proving statistically exceptional transitions. 

\subsection{RQ3: Temporal versus Aggregate Representations}

To examine whether the temporal patterns were reducible to aggregate representations of the same regulatory processes, we compared the DTW-PAM temporal profiles with aggregate-only clustering and aggregate-feature classification. Table \ref{tab:robustness} summarizes these aggregate-baseline results together with robustness checks for stability and recoverability.

\begin{table*}[htbp]
\caption{Stability, recoverability and aggregate-baseline checks}
\label{tab:robustness}
\centering
\scriptsize
\setlength{\tabcolsep}{4pt}
\renewcommand{\arraystretch}{1.15}
\begin{tabularx}{\textwidth}{@{}p{0.28\textwidth}p{0.31\textwidth}p{0.08\textwidth}X@{}}
\toprule
Analysis & Metric & Estimate & 95\% CI / Details \\
\midrule
Bootstrap cluster stability & Mean adjusted Rand index & 0.204 & [-0.034, 1.000] \\
Temporal feature classifier & Accuracy & 0.878 & [0.829, 0.923] \\
Temporal feature classifier & Balanced accuracy & 0.803 & [0.719, 0.875] \\
Temporal feature classifier & Macro-F1 & 0.809 & [0.728, 0.874] \\
Temporal feature classifier & F1, Search-Oriented Regulators & 0.924 & [0.890, 0.954] \\
Temporal feature classifier & F1, Time-Monitoring Regulators & 0.694 & [0.556, 0.800] \\
Aggregate-only PAM vs. DTW-PAM profiles & Adjusted Rand index & 0.017 & --- \\
Aggregate-only PAM vs. DTW-PAM profiles & Raw agreement after one-to-one label alignment & 0.579 & --- \\
Aggregate feature classifier & Accuracy & 0.845 & [0.790, 0.895] \\
Aggregate feature classifier & Balanced accuracy & 0.732 & [0.649, 0.818] \\
Aggregate feature classifier & Macro-F1 & 0.746 & [0.658, 0.823] \\
\bottomrule
\end{tabularx}

\vspace{1mm}
\begin{minipage}{\textwidth}
\footnotesize Note. The supervised classifier assesses recoverability of cluster-derived labels from features, not independent reproduction of the clustering solution. Bootstrap ARI assesses stability of the clustering solution under sample perturbation.
\end{minipage}
\end{table*}

Aggregate-only clustering based on total regulatory durations and event counts showed little agreement with the DTW-PAM temporal profiles (ARI = 0.017) with 57.9\% raw agreement after one-to-one label alignment. The low agreement between aggregate-only clustering and the DTW-PAM temporal profiles indicates that whole-task aggregate indicators did not recover the same learner grouping as the segmented temporal representation. At the same time, aggregate features predicted the temporal profile labels above chance (accuracy = 0.845, 95\% CI [0.790, 0.895], balanced accuracy = 0.732, 95\% CI [0.649, 0.818], macro-F1 = 0.746, 95\% CI [0.658, 0.823]). The aggregate-baseline findings indicate that aggregate indicators captured part of the profile distinction, but they did not reproduce the same grouping as the temporal representation.

Robustness checks provided complementary evidence. Bootstrap stability was limited (mean ARI = 0.204, 95\% CI [-0.034, 1.000]), indicating that exact profile assignments were sensitive to sample perturbation. In contrast, the multinomial logistic regression classifier recovered the profile labels from the segmented temporal feature space (accuracy = 0.878, 95\% CI [0.829, 0.923], balanced accuracy = 0.803, 95\% CI [0.719, 0.875], macro-F1 = 0.809, 95\% CI [0.728, 0.874]). Profile-specific performance was stronger for Search-Oriented Regulators (F1 = 0.924, 95\% CI [0.890, 0.954]) than for Time-Monitoring Regulators (F1 = 0.694, 95\% CI [0.556, 0.800]). The confusion matrix showed that 134 of 144 Search-Oriented learners and 25 of 37 Time-Monitoring learners were correctly classified in the 181-student test set.

The aggregate-baseline and recoverability analyses show that temporal and aggregate representations answered different questions. Aggregate indicators were informative about overall regulatory engagement, but preserving temporal organization changed how learners were grouped and supported stronger label recovery than aggregate features, particularly for the smaller Time-Monitoring profile. However, the limited bootstrap stability indicates that the identified patterns should be treated as task-level temporal regulatory configurations rather than stable durable learner attributes.

\subsection{RQ4: Writing-Related Task-Production Behaviors Across Temporal Patterns}

Writing-related activity was present in both profiles, but between-profile differences were small and uncertain. Search-Oriented Regulators showed slightly higher mean writing duration than Time-Monitoring Regulators (M = 473,283.25 ms, SD = 399,184.34 vs. M = 428,430.91 ms, SD = 347,830.31) with a small effect size, mean difference = 44,852.34 ms, 95\% CI [-24,215.30, 114,877.80], d = 0.115, 95\% CI [-0.063, 0.292]. The difference in writing event frequency was also small (M = 13.91, SD = 7.23 vs. M = 13.41, SD = 6.82), mean difference = 0.50 events, 95\% CI [-0.90, 1.89], d = 0.070, 95\% CI [-0.124, 0.268]. The small between-profile differences in writing duration and writing event frequency indicate that the temporal regulatory patterns were not primarily reducible to writing quantity.

\subsection{Implementation Context and Scaffold Exposure Checks}

Because the sample was multinational and multilingual, we examined whether profile membership was strongly associated with country or task language. Profile membership showed a statistically significant but small association (Country: Cramer's V = 0.149, p = .010 and Task language: Cramer's V = 0.118, p = .018). Both profiles appeared in all countries. In the UAE, 110 of 137 students were Search-Oriented Regulators (80.3\%) and 27 were Time-Monitoring Regulators (19.7\%). In Australia, 69 of 85 students were Search-Oriented Regulators (81.2\%) and 16 were Time-Monitoring Regulators (18.8\%). In India, 64 of 92 students were Search-Oriented Regulators (69.6\%) and 28 were Time-Monitoring Regulators (30.4\%). In China, 181 of 211 students were Search-Oriented Regulators (85.8\%) and 30 were Time-Monitoring Regulators (14.2\%). In Brazil, 55 of 76 students were Search-Oriented Regulators (72.4\%) and 21 were Time-Monitoring Regulators (27.6\%). By task language, the English group included 243 Search-Oriented Regulators (77.4\%) and 71 Time-Monitoring Regulators (22.6\%) out of 314 students. The Simplified Chinese group included 181 Search-Oriented Regulators (85.8\%) and 30 Time-Monitoring Regulators (14.2\%) out of 211 students. The Portuguese group included 55 Search-Oriented Regulators (72.4\%) and 21 Time-Monitoring Regulators (27.6\%) out of 76 students. The country and task-language distributions suggest that profile membership was not confined to a single national or linguistic context although modest contextual variation should be considered when interpreting the patterns.

Because the task included adaptive AI-generated scaffolds, we also examined whether profile membership was associated with overall scaffold exposure. The mean number of scaffolds received was similar across profiles: Search-Oriented Regulators received 1.01 scaffolds on average (SD = 1.03) whereas Time-Monitoring Regulators received 1.14 scaffolds on average (SD = 1.14), mean difference = -0.13, 95\% CI [-0.34, 0.08], Cohen's d = -0.126, 95\% CI [-0.332, 0.078]. The proportion of students receiving at least one scaffold was also nearly identical across profiles, 57.2\% for Search-Oriented Regulators and 56.6\% for Time-Monitoring Regulators, Cramer's V = 0.005, p = .915. The scaffold-exposure results therefore suggest that the profiles were not explained by overall scaffold exposure although scaffold timing and immediate scaffold responses were not modeled.

\subsection{Sensitivity Analyses across Temporal Window Lengths}

Sensitivity analyses examined whether the profile structure depended on temporal window length. A two-profile solution was preferred across all tested temporal granularities. The preferred solutions had k = 2 for 2-minute windows (silhouette = 0.185; cluster sizes = 440 and 161), 3-minute windows (silhouette = 0.149; cluster sizes = 479 and 122) and 5-minute windows (silhouette = 0.261; cluster sizes = 510 and 91). However, agreement in learner assignments across window specifications was low. The 2-minute and 3-minute solutions had ARI = -0.018 and 62.2\% raw agreement after one-to-one label alignment whereas the 5-minute and 3-minute solutions had ARI = -0.042 and 68.6\% raw agreement after one-to-one label alignment. The sensitivity analyses therefore showed that the number of profiles was relatively consistent across temporal granularities, but the assignment of individual learners to profiles was not. The low learner-assignment agreement across window lengths indicates that temporal granularity materially affects profile membership and that the 3-minute solution should be interpreted as one theoretically and analytically defensible representation rather than as a uniquely stable partition. 

\subsection{Sensitivity Analyses across Temporal Window Lengths}

\begin{figure}[!htbp]
\centering
\includegraphics[width=0.75\linewidth]{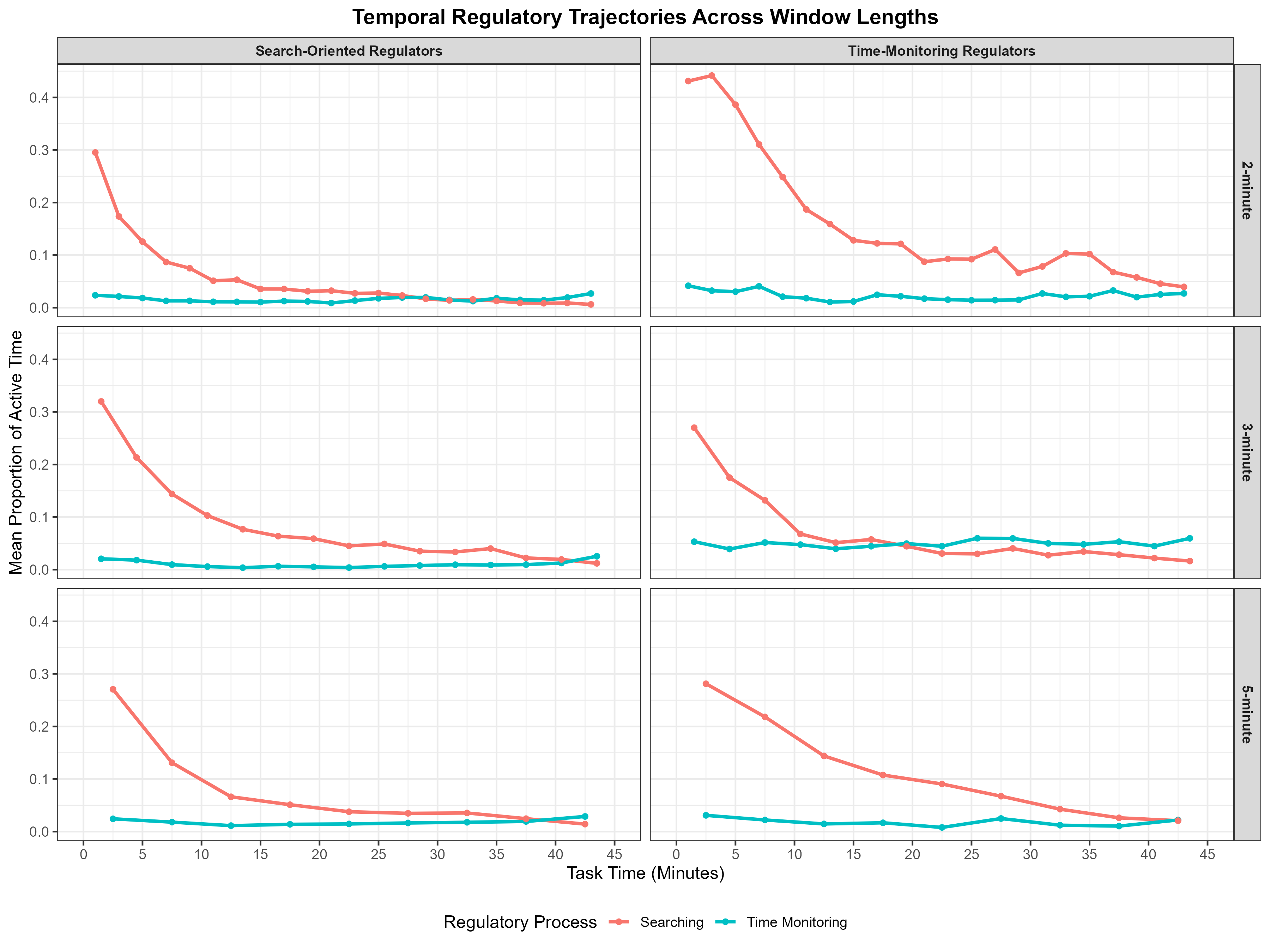}
\caption{Temporal regulatory trajectories across 2-, 3- and 5-minute windows for the two identified profiles. The trajectories represent mean proportions of active time devoted to searching and time monitoring. Profile labels were aligned with the primary 3-minute solution based on learner membership agreement.}
\label{fig:temporal_trajectories}
\end{figure}

Bootstrap consensus clustering across 500 resamples provided complementary evidence about profile consistency. Mean within-profile consensus was 0.753 for Search-Oriented Regulators and 0.747 for Time-Monitoring Regulators, compared with between-profile consensus values of 0.509 for both profiles. These results indicated greater co-clustering within the identified profiles than between them although the limited bootstrap ARI suggested that individual profile assignments remained sensitive to resampling. Comparisons of regulatory trajectories across window lengths (Figure~\ref{fig:temporal_trajectories}) revealed differences in profile-level consistency. For Search-Oriented Regulators, searching trajectories were highly correlated between the 2-minute and 3-minute solutions ($r = 0.980$) and between the 5-minute and 3-minute solutions ($r = 0.995$). In contrast, time-monitoring trajectories for Time-Monitoring Regulators showed considerably weaker correspondence across the same comparisons ($r = 0.062$ and $r = 0.206$, respectively). Thus, the search-oriented temporal pattern showed greater consistency across window specifications whereas the time-monitoring pattern was more sensitive to temporal granularity.

\section{Discussion}

The present study examined the temporal patterns of COPES-based regulatory processes (RQ1), how regulatory processes were organized within those patterns (RQ2), whether preserving their temporal organization provided information beyond aggregate measures of the same processes (RQ3), and whether the resulting patterns reflected regulation rather than writing-related task production (RQ4). The analyses across the four research questions showed that temporal organization provided information about learners’ regulation that was not captured by overall levels of regulatory engagement alone. Prior research had already established the value of temporal approaches for examining SRL sequences, strategies and trajectories \parencite{Saint2020a,AhmadUzir2020,Alghamdi2025}. The contribution of the present study is in directly testing what temporal representation added beyond aggregate representations of the same regulatory processes and in distinguishing regulatory organization from task-production activity. In doing so, the study extended prior trace-based SRL measurement research by showing how previously established regulatory dimensions can be examined as temporal configurations rather than only as overall levels of engagement.

\subsection{RQ1: Temporal Patterns of Regulatory Engagement}

The DTW-PAM analysis identified two temporal regulatory patterns: Search-Oriented Regulators and Time-Monitoring Regulators. Search-Oriented Regulators represented the majority of students and were characterized by stronger engagement with searching and information navigation. Time-Monitoring Regulators represented a smaller profile and were characterized by substantially greater engagement with monitoring time constraints.

The two temporal regulatory patterns reflected different configurations of task-relevant regulatory activity rather than a simple distinction between high and low SRL. The present two-profile solution differs from the five temporal profiles reported by \textcite{Alghamdi2025} which were characterized by varying engagement with reading, writing, evaluation and monitoring across a multi-text writing task. In the present study, the distinction was concentrated more specifically around searching and time monitoring, reinforcing the need to interpret temporal SRL patterns in relation to the regulatory processes represented and the task context. In a multi-source writing task, searching is theoretically central because learners must locate, revisit and coordinate information across sources \parencite{Britt2018,List2019,Rakovic2022}. Time monitoring is also meaningful because the task was constrained to 45 minutes and required students to allocate time across reading, annotation review, planning and writing. Prior work has shown that the timing and ordering of learning tactics are important for understanding SRL \parencite{AhmadUzir2020,Saint2022}. The present findings extend this work by showing that, in AI-scaffolded multi-source writing, searching and time monitoring were the regulatory processes around which distinct whole-task temporal configurations were organized.

The two identified temporal regulatory patterns should be interpreted with attention to their analytic limits. The modest silhouette value and limited bootstrap stability indicate that the patterns are context-dependent configurations of regulatory activity in this AI-scaffolded writing context. The limited stability of otherwise interpretable temporal patterns extends prior temporal learning analytics research \parencite{Knight2017,Chen2018,Saint2022} by showing that temporal profile solutions should be evaluated for robustness rather than interpreted on theoretical meaningfulness alone.

\subsection{RQ2: Temporal Organization of Regulatory Processes}

Prior SRL sequence and process-mining studies have shown that regulatory processes are meaningfully organized through ordered transitions rather than isolated events \parencite{Bannert2014,Saint2020b,Nath2024,Zhao2025}. In the present study, motif and transition analyses clarified how the identified temporal patterns were internally organized. Search-Oriented Regulators were characterized by repeated searching, whereas Time-Monitoring Regulators were characterized by frequent Searching $\rightarrow$ Monitoring for Time Constraints and Monitoring for Time Constraints $\rightarrow$ Monitoring for Time Constraints motifs, indicating that time monitoring was more central to the regulatory organization of the smaller profile.

The transition-lift analysis clarified how the motif results should be used to answer RQ2. The goal of RQ2 was not only to identify frequent dominant-state sequences, but also to determine whether those sequences revealed meaningful organization of regulatory processes within each temporal profile, consistent with prior temporal SRL work using sequence, motif and transition-based analyses to interpret regulatory organization \parencite{Kinnebrew2013,Bannert2014,Saint2020a,Nath2024}. Frequent motifs can partly reflect the base rates of individual processes, and the lift analysis helped distinguish recurrent dominant-state patterns from transitions that were over-represented beyond process prevalence. Searching $\rightarrow$ Searching was common in the Search-Oriented profile, but the lift analysis indicated that this motif was not over-represented beyond what might be expected given the high prevalence of searching as a dominant state. Similarly, the time-monitoring motifs in the Time-Monitoring profile reflected the greater prevalence of time monitoring in that profile. The transition-lift results therefore address the interpretive gap motivating RQ2 by showing that motifs made profile organization more transparent, while also cautioning against treating frequent motifs as statistically exceptional regulatory transitions.

The distinction between frequent motifs and over-represented transitions is important for the contribution of the present study. Prior work has already examined SRL sequences and transitions using process mining, sequence analysis and ordered network approaches \parencite{Bannert2014,Saint2020b,Nath2024,Zhao2025}, but the present analysis used motifs and transitions as an interpretive layer for cluster-derived temporal profiles. The profiles were not interpreted only from cluster membership or average process duration; they were interpreted through the recurring dominant states that structured learners' activity. This approach addresses the gap motivating RQ2 by making the internal organization of each temporal profile more transparent and by showing which dominant regulatory states supported the Search-Oriented and Time-Monitoring labels.

\subsection{RQ3: Temporal Versus Aggregate Representations}

The aggregate-baseline analysis provides the main answer to RQ3. Aggregate-only clustering based on total regulatory durations and event counts showed little agreement with the DTW-PAM temporal profiles, indicating that whole-task aggregate indicators did not recover the same learner grouping as the segmented temporal representation. At the same time, aggregate features predicted the temporal profile labels above chance, suggesting that the temporal profiles were partly related to learners' overall levels of regulatory engagement. The appropriate conclusion is therefore not that aggregate indicators are uninformative, but that they provide an incomplete representation of how regulation was organized across task time. Because the temporal and aggregate analyses also differed in their feature representations and distance metrics, their divergence should not be attributed exclusively to temporal information. Instead, the comparison demonstrates that the choice of representation materially affects the regulatory patterns identified. The contribution of temporal representation lies not in establishing superior learner classifications, but in making the progression and coordination of regulatory engagement observable beyond whole-task summaries. This divergence extends prior temporal SRL research showing that sequence, timing and temporal organization are important for understanding SRL beyond simple frequencies or durations \parencite{Bannert2014,Saint2020a,Saint2022,Nath2024,Alghamdi2025}.

The comparison between DTW-PAM profiles and aggregate baselines clarifies the specific contribution of temporal modeling to RQ3. Prior temporal SRL research has shown that sequence, timing and process organization can reveal aspects of regulation that are not visible in whole-task frequencies or durations \parencite{Bannert2014,Saint2020a,Saint2022,Nath2024,Alghamdi2025}. However, the literature has less often tested whether temporal representations of the same theoretically grounded processes produce different learner groupings than aggregate representations. The present analysis addressed this gap by directly comparing temporal profiles with aggregate-only clustering and aggregate-feature classification based on the same COPES-grounded regulatory processes. The DTW-PAM profiles were not simply high- versus low-engagement groups and were not primarily reducible to writing quantity. The temporal representation instead captured how regulatory processes such as searching and time monitoring were distributed and coordinated across the task. The stronger performance of the segmented feature classifier, especially for the smaller Time-Monitoring profile, further suggests that time-sliced regulatory features retained information that was partially lost when the same processes were collapsed into whole-task totals.

The stability and recoverability analyses qualify the novelty claim by showing both the value and the limits of temporal profiling. Trace-based SRL measurement research emphasizes that indicators derived from log data require careful validation because event counts or durations do not automatically provide valid evidence of regulatory processes \parencite{Fan2022,Osakwe2024,Winne2020}. The present study extends this validity concern to temporal profiling by evaluating whether cluster-derived temporal labels were recoverable from segmented regulatory features and whether the unsupervised clustering structure was stable under resampling. The supervised classifier showed that the cluster-derived labels were learnable from the segmented regulatory feature space, but this should not be interpreted as independent reproduction of the clustering solution because the labels were assigned using the full DTW-PAM solution before the train-test split. Bootstrap ARI addressed a different question: whether the unsupervised clustering structure was stable under sample perturbation. The combined recoverability and bootstrap results indicate that temporal modeling added information beyond aggregate engagement levels, but that exact profile membership was sensitive to resampling. The temporal profiles are therefore useful for characterizing task-level temporal configurations in this dataset, but they should not be treated as stable durable learner attributes. The distinction between unstable individual assignments and recurring regulatory configurations is important: low cluster stability does not necessarily imply an absence of interpretable temporal structure. The consensus clustering results further qualified the interpretation of profile stability. Although within-profile consensus exceeded between-profile consensus, the modest separation along with the low bootstrap ARI indicated that the profiles exhibited some reproducible co-clustering structure without supporting stable individual classifications. This distinction reinforces the importance of evaluating both profile-level consistency and individual assignment stability when interpreting temporal SRL patterns.

\subsection{RQ4: Separating Regulation from Task Production}
RQ4 addressed the possibility that temporal regulatory profiles in a writing task might be artifacts of task-production behavior rather than differences in regulatory organization. Trace-based SRL research has emphasized that log indicators require careful theoretical interpretation because the same observable action can support different inferences depending on the task context and analytic representation \parencite{Fan2022,Osakwe2024,Winne2020}. This validity concern is especially important in multi-source writing, where writing-related actions can instantiate cognitive operations such as assembling, rehearsing and translating, but writing duration and event frequency can also reflect production speed, typing behavior or output demands \parencite{Graham2017,Winne2018b}. The RQ4 results addressed this gap by demonstrating that writing-related activity was present in both profiles and that differences in writing duration and event frequency were small and uncertain. The temporal regulatory patterns were therefore not primarily explained by how much students wrote. The contribution of this analysis is to demonstrate a practical strategy for temporal SRL profiling in writing tasks: writing-related operations can be excluded from the clustering model to avoid defining profiles by production quantity, and then reintroduced as descriptors to evaluate whether the resulting regulatory profiles are reducible to writing behavior.

The small role of writing quantity in differentiating the profiles should not be interpreted as evidence that writing is never regulatory. Writing can instantiate cognitive operations such as assembling, rehearsing and translating, and it is central to task completion in writing environments \parencite{Graham2017,Winne2018b}. However, simple trace indicators of writing frequency or duration may also reflect factors other than regulation, such as production fluency, typing behavior, pausing or task-output requirements, because trace indicators require careful interpretation in relation to task context and assumed cognitive operations \parencite{Graham2017,Winne2018b,Fan2022,Osakwe2024,Winne2020}. Therefore, writing quantity may not function as a clean indicator of regulation.

Prior trace-based SRL measurement work emphasizes that mapping trace data to SRL processes is a validity problem rather than a purely technical step \parencite{Fan2022,Osakwe2024,Winne2020}. The present analysis extends this validity argument to temporal profiling in writing tasks. By excluding writing-related operations from the primary clustering model and retaining them as task-production descriptors, the analysis avoided defining regulatory patterns by writing amount. The regulatory profiles instead reflected differences in the organization of searching, time monitoring and related regulatory activity, while writing descriptors showed that those patterns were not simply differences in writing quantity.

\subsection{Implications}

The temporal SRL profiles identified in this study have implications for adaptive scaffolding in AI-supported writing environments. Many adaptive systems trigger support when a single expected action is missing, such as failing to open a rubric or failing to check the timer \parencite{Lim2024,Li2025a}. The distinction between search-oriented and time-monitoring regulatory trajectories suggests that support may be more informative when it also considers broader patterns of regulation. For example, learners in a search-oriented pattern may benefit from prompts that help them evaluate whether their searching is purposeful, connected to task standards and feeding into writing. Learners in a time-monitoring pattern may benefit from prompts that help them convert time awareness into concrete planning or prioritization. The use of temporal profiles to inform adaptive learner support is consistent with calls for AI systems that support learner agency and meaningful learning rather than merely optimizing short-term task performance \parencite{Darvishi2024,Fan2025,Yan2024,Yan2025}. The present study did not examine learners' immediate responses to individual scaffold messages and should therefore not be interpreted as evidence of scaffold responsiveness. These findings motivate hypotheses for trajectory-sensitive scaffolding rather than providing evidence that profile-based adaptive interventions would improve learning outcomes. Instead, the profile-level evidence suggests that future adaptive systems may benefit from considering learners' broader regulatory trajectories alongside isolated actions. Future work should examine how scaffold timing, content and learner responsiveness interact with temporal SRL profiles, building on prior work on adaptive scaffolding and scaffold compliance \parencite{Lim2024,Li2025a,Saint2024,Alghamdi2026}. The distinction between temporal regulatory profiles and writing quantity also has implications for teacher-facing analytics dashboards. Dashboards that focus only on writing quantity may obscure important differences in how students regulate their work. Temporal profiles can complement aggregate indicators by showing how regulatory engagement unfolds during the task, but the present profiles should be used as diagnostic signals rather than definitive classifications because they were sensitive to temporal granularity and were not stable durable learner attributes.

\subsection{Limitations and Future Directions}
Several limitations should guide the interpretation of the temporal SRL profiles identified in this study. The profiles should be interpreted as exploratory temporal patterns rather than fixed durable learner attributes because bootstrap stability was limited even though profile labels were recoverable from the segmented regulatory features. Future studies should examine whether similar temporal patterns emerge in independent samples and different task contexts. The analysis also depended on temporal windowing: although a two-profile solution was preferred across 2-, 3- and 5-minute windows, learner assignment agreement across window lengths was low. The 3-minute solution should therefore be interpreted as a theoretically motivated and analytically useful representation rather than as a uniquely stable partition of learners. The trajectory comparisons further showed that searching patterns were relatively consistent across window lengths whereas time-monitoring patterns were more sensitive to temporal granularity. Along with the modest consensus separation, these findings suggest that the reproducibility of temporal regulatory patterns varies across processes and should not be inferred solely from the recurrence of a two-profile solution. The learning environment delivered adaptive AI-generated scaffolds and overall scaffold exposure did not differ meaningfully across profiles; however, scaffold timing and immediate pre/post-scaffold responses were not modeled. The identified temporal patterns should therefore be interpreted as emerging within an adaptive learner-system environment rather than as purely learner-generated regulatory trajectories. Although both profiles appeared across national contexts, country and task language were closely linked in the present sample, preventing their independent contributions to profile membership from being established. The sequence motif analysis also reduced each 3-minute window to a single dominant regulatory process, which supported interpretable motif and transition analyses but may have obscured co-occurring regulatory processes within the same window. Because the identified profiles were not validated against learning gains or writing quality, their educational significance remains interpretive rather than outcome-validated. Future studies could use multi-label sequence representations, multimodal data or finer-grained event-level methods to capture concurrent regulation and examine whether the identified temporal SRL patterns predict essay quality, learning gains, transfer performance or responsiveness to AI scaffolds after accounting for prior knowledge, task context and scaffold exposure.

\section{Conclusion}

The present study examined temporal SRL patterns in an AI-scaffolded multi-source writing task using COPES-grounded trace data and segmented temporal profiling. By representing regulatory processes as whole-task multivariate trajectories, we identified two temporal patterns of regulatory engagement: Search-Oriented Regulators and Time-Monitoring Regulators. The two temporal patterns were not stable durable learner attributes, but dynamic task-level configurations that reflected how students organized searching, time monitoring and related regulatory activity over the session. Additional robustness analyses revealed some consistency in within-profile co-clustering and search-oriented trajectories across temporal granularities while highlighting the greater sensitivity of time-monitoring trajectories and individual profile assignments. Motif, transition and aggregate-baseline analyses showed that temporal modeling added interpretive value beyond session-level counts alone while writing descriptors indicated that the profiles were not simply differences in writing quantity. The present study contributes a cautious, theory-grounded approach for using temporal trace analytics to characterize how students regulate learning in AI-scaffolded writing environments.

\clearpage

\section*{Declarations}

\textbf{Corresponding Authors:} Correspondence concerning the present study should be addressed to Onur Ramazan at \href{mailto:oramazan@hku.hk}{oramazan@hku.hk} or Dragan Gašević at \href{mailto:dgasevic@hku.hk}{dgasevic@hku.hk}.

\textbf{Funding:} This research was supported by the Australian Government through the Australian Research Council (Project Numbers: DP240100069 and DP220101209) and by the Jacobs Foundation (Project Number: CELLA 2 CERES).

\textbf{Competing Interests / Conflicts of Interest:} The authors declare that they have no known competing financial interests or personal relationships that could have appeared to influence the work reported in this paper.

\textbf{Ethics Statement:} The present study has been conducted in accordance with the American Psychological Association (APA) ethical standards.

\textbf{Ethics Approval:} The present study has been approved by the Monash University Human Research Ethics Committee (Approval No. 35965).

\textbf{Consent to Participate:} Written informed consent was obtained from all individual participants included in the study.

\textbf{Consent for Publication:} Participants provided informed consent for the publication of de-identified/anonymized data.

\textbf{Data Availability:} The de-identified data that support the findings of this study may be available from the corresponding authors upon reasonable request.

\textbf{Code Availability:} The complete script for the main analyses is available from the corresponding authors upon reasonable request.

\textbf{Full Outputs:} Full and detailed outputs are available from the corresponding authors upon reasonable request.

\textbf{Manuscript Status:} The present manuscript is currently undergoing the peer-review process for publication in a journal.

\clearpage
\clearpage
\pagestyle{plain}
\printbibliography[title={References}]

\end{document}